%% file: manuscript.tex
\documentclass[11pt,a4paper]{article}
\pdfoutput=1
\PassOptionsToPackage{hyperfootnotes=false}{hyperref}
\usepackage{jheppub}
\usepackage{booktabs,longtable,placeins}
\input glyphtounicode
\graphicspath{{JHEP_figures/}}

\newcommand{\pt}{p_{\mathrm T}}
\newcommand{\snn}{\sqrt{s_{\mathrm{NN}}}}

\newcommand{\GeV}{\,\mathrm{GeV}}
\newcommand{\TeV}{\,\mathrm{TeV}}
\newcommand{\GeVc}{\,\mathrm{GeV}/c}

\newcommand{\aicc}{\mathrm{AICc}}
\newcommand{\datafit}{\text{Data/Fit}}

\title{Probing the crossover to power-law tails in identified-hadron spectra}
\author[a,b,1]{Ke-Ming Shen,}
\author[a,b]{Yang Liu}
\author[b,1]{and Ben-Wei Zhang\note{Corresponding authors.}}
\affiliation[a]{School of Science, East China University of Technology,\\
  Nanchang 330013, China}
\affiliation[b]{Key Laboratory of Quark and Lepton Physics (MOE), Central China Normal University,\\
  Wuhan 430079, China}
\emailAdd{shen\string_keming@ecut.edu.cn}
\emailAdd{bwzhang@ccnu.edu.cn}

\abstract{The crossover from a nearly exponential spectrum to a power-law tail provides a test of nonextensive descriptions of identified hadrons. We compare the Boltzmann--Gibbs, Tsallis and Kaniadakis kernels on common data within each spectrum in \(pp\), Au+Au and Pb+Pb, using Bayesian inference, the corrected Akaike information criterion (AICc) and fixed high-momentum holdouts. After removal of the kinematic factor, the Kaniadakis kernel has a convex local inverse slope, compared with the linear slope of the Tsallis kernel. In the ALICE Pb+Pb data at \(5.02\TeV\), Kaniadakis gives lower AICc than Tsallis for nine of ten charged-kaon spectra and all ten proton spectra under each of four error treatments. For pions in the three most central Pb+Pb classes, the high-momentum holdout favors Kaniadakis once the fit cutoff rises from \(2\) to \(3\GeVc\), with either statistical errors alone or combined point errors. The selected \(pp\) and most peripheral Pb+Pb holdouts favor Tsallis, and the predictive coverage in central Pb+Pb remains limited. Matching the momentum windows at \(2.76\) and \(5.02\TeV\) reduces the apparent energy dependence of the kaon and proton deformation parameters.}


\begin{document}
\maketitle
\flushbottom

\section{Introduction}\label{sec:intro}

Identified-hadron transverse-momentum (\(\pt\)) spectra connect soft particle production to the high-momentum tail in \(pp\) and nucleus--nucleus collisions. In nuclear collisions, collective evolution shapes the low-\(\pt\) spectrum, while hard scattering and fragmentation contribute at high \(\pt\) \cite{aliceReview,blast,dong}. The change in slope between these regions depends on the collision system and hadron species. The crossover therefore provides a test of how phenomenological distributions describe the measured spectral shape.

The Boltzmann--Gibbs (BG) exponential provides a reference with a constant logarithmic slope in transverse kinetic energy. The Tsallis \(q\)-exponential extends this reference by allowing the slope to flatten continuously toward a power law with one additional parameter \cite{tsallis}. This form has been used successfully to describe identified-hadron spectra at RHIC and the LHC \cite{cleymans,shenUniverse}.

On the other hand, the Kaniadakis \(\kappa\)-exponential is derived from the relativistic composition of momenta \cite{kaniadakis,kaniadakisPowerLaw}. It also approaches a power law, and its logarithm remains closer to the BG form near the origin at a common initial slope. Thus the two deformations can have the same asymptotic power-law index and still differ through the crossover. Our earlier studies applied the Kaniadakis kernel in a two-component Pb+Pb description \cite{shenBiroWang} and compared it with BG and Tsallis for identified charged hadrons \cite{shenKappa}. Building on that work, we test how the crossover shape affects the predicted high-\(\pt\) tail.

We compare how well each kernel describes the fitted interval and how accurately it predicts the high-\(\pt\) tail. The corrected Akaike information criterion (AICc)~\cite{hurvich} ranks the models within the fitted interval. Predictions for a fixed set of high-\(\pt\) bins test how well the models extrapolate. The ALICE \(pp\) and Pb+Pb data at \(5.02\TeV\) allow this comparison at a common energy and binning across the published Pb+Pb pion centrality classes. The wider \(pp\), Au+Au and Pb+Pb survey places these results in the context of different hadron species and momentum ranges. The local inverse slope reveals how the shapes of the fitted spectra differ through the crossover.

Section~\ref{sec:models} introduces the common kinematics and the three kernels. Section~\ref{sec:results} presents the spectral fits, high-\(\pt\) predictions, local slopes and matched-window comparisons. Section~\ref{sec:outlook} summarizes the implications for the interpretation of spectral deformation. Appendix~\ref{app:methods} describes the fitting procedures and uncertainty analysis.

\section{Spectral models}\label{sec:models}

All three models use the same kinematics and yield convention. In natural units, a hadron of mass \(m\) has transverse mass \(m_{\mathrm T}=(m^2+\pt^2)^{1/2}\) and transverse kinetic energy \(E_{\mathrm T}=m_{\mathrm T}-m\). For model \(M\), the yield is
\begin{equation}
y_{M}(\pt)=A_M g(\pt) F_M(x).
\label{eq:spectrum}
\end{equation}
Here \(A_M\) is a free normalization, \(T_M\) is the effective temperature and the kernel argument is \(x=E_{\mathrm T}/T_M\). The invariant yield \(Y_{\rm inv}=(2\pi\pt N_{\rm evt})^{-1}\mathrm{d}^2N/(\mathrm{d}\pt\,\mathrm{d}y)\) uses \(g=1\). The corresponding per-event differential yield uses \(g=\pt\), with the constant \(2\pi\) absorbed in \(A_M\). The same conversion applies to the data and the model.

The three kernels are
\begin{align}
F_{\mathrm{BG}}(x)&=\exp(-x),\\
F_q(x)&=[1+(q-1)x]^{-1/(q-1)},\label{eq:tsallis}\\
F_\kappa(x)&=\left(\sqrt{1+\kappa^2 x^2}-\kappa x\right)^{1/\kappa}
     =\exp\left[-\frac{\operatorname{arsinh}(\kappa x)}{\kappa}\right].
\label{eq:kernels}
\end{align}
For \(q\to1\) and \(\kappa\to0\), the deformed kernels recover the BG limit. For the bare \(q\)-exponential used here, the asymptotic power-law index is \(1/(q-1)\). For the \(\kappa\)-exponential it is \(1/\kappa\). These indices refer to the kernels before multiplication by \(g(\pt)\). The thermodynamically consistent Tsallis convention often uses the power \(-q/(q-1)\) together with its own kinematic prefactor \cite{cleymans}. Here we use the bare Tsallis kernel in eq.~\eqref{eq:tsallis} with the same \(g\) as the other two models. The inverse negative logarithmic slope of the kernel at \(E_{\mathrm T}=0\) is \(T_M\). A freeze-out interpretation of this effective temperature requires accounting for collective flow, feed-down and hard production.

Expanding the logarithms at \(x=0\) separates the soft-region curvature from the high-energy power-law indices,
\begin{align}
\ln F_q(x)&=-x+\tfrac12(q-1)x^2-\tfrac13(q-1)^2x^3+\mathcal{O}(x^4),\label{eq:expansionq}\\
\ln F_\kappa(x)&=-x+\tfrac16\kappa^2x^3+\mathcal{O}(x^5).
\label{eq:expansions}
\end{align}
At fixed \(T\), the quadratic term of \(\ln F_q\) gives a finite curvature at the origin. Inversion symmetry makes \(\ln F_\kappa\) odd in \(x\), so its curvature vanishes at the origin and develops at finite \(x\). Data spanning the change from the nearly exponential core to the tail can resolve this difference.

\section{Results and discussion}\label{sec:results}

\subsection{Fits to the measured spectra}\label{sec:residuals}

\begin{figure}[!tp]
\centering
\makebox[\textwidth][c]{\includegraphics[width=1.12\textwidth,height=.77\textheight,keepaspectratio]{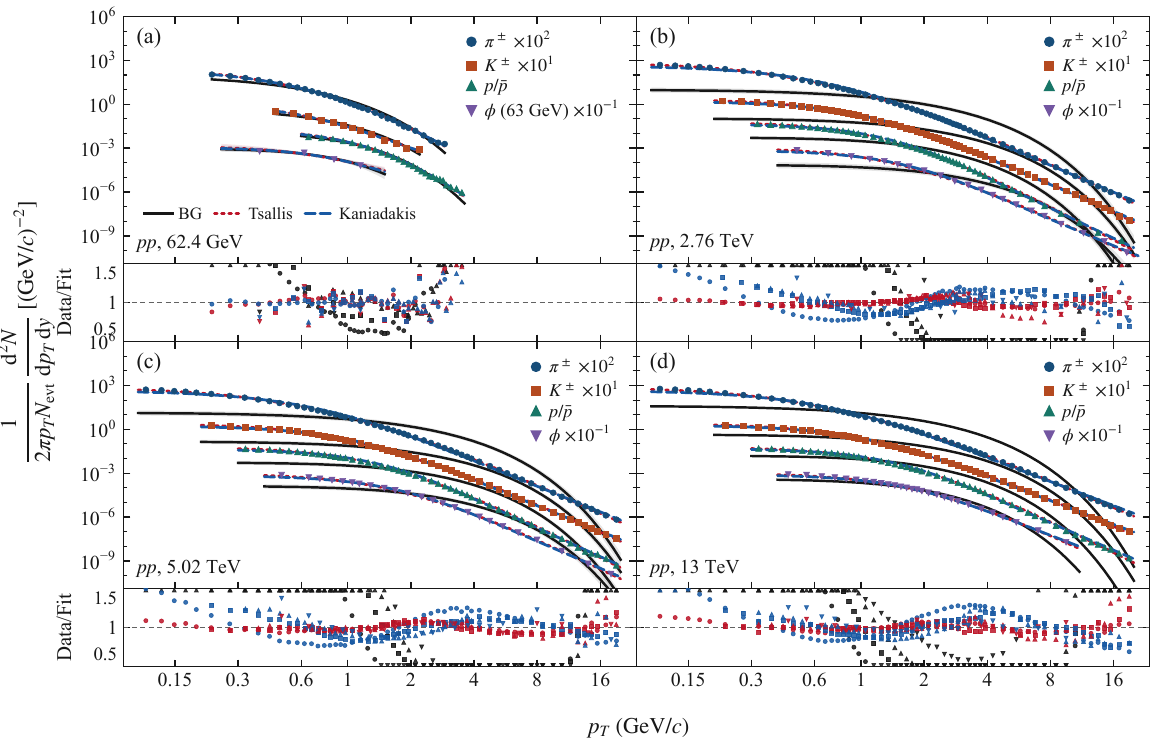}}
\caption{Fits to \(\pi^\pm\), \(K^\pm\), \(p/\bar p\) and \(\phi(1020)\) in \(pp\) collisions. The upper-left panel uses BRAHMS pion and kaon data and PHENIX proton data at \(62.4\GeV\) \cite{brahms,phenixpp}, together with the \(63\GeV\) AFS \(\phi\) data from the CERN ISR \cite{afs}. The other panels use ALICE data at \(2.76\TeV\) \cite{alice276hard,alice276phi}, \(5.02\TeV\) \cite{alice502light,alice502phi} and \(13\TeV\) \cite{alice13}. The common ordinate is the invariant yield per inelastic event, with charge averaging for \(\pi^\pm\), \(K^\pm\) and \(p/\bar p\). The \(62.4\GeV\) BRAHMS normalization uses \(\sigma_{\mathrm{inel}}^{pp}=36\,\mathrm{mb}\) \cite{brahms}. We apply the same cross-section conversion to the PHENIX proton data \cite{phenixpp} and use it as a nearby-energy approximation for the \(63\GeV\) AFS measurement. The spectra and fits are scaled by the indicated display factors. The lower panels show \(\datafit\), with out-of-range values marked at the frame. The bands span the pointwise 68\% posterior intervals.}
\label{fig:pp}
\end{figure}

\begin{figure}[!tp]
\centering
\makebox[\textwidth][c]{\includegraphics[width=1.12\textwidth,height=.79\textheight,keepaspectratio]{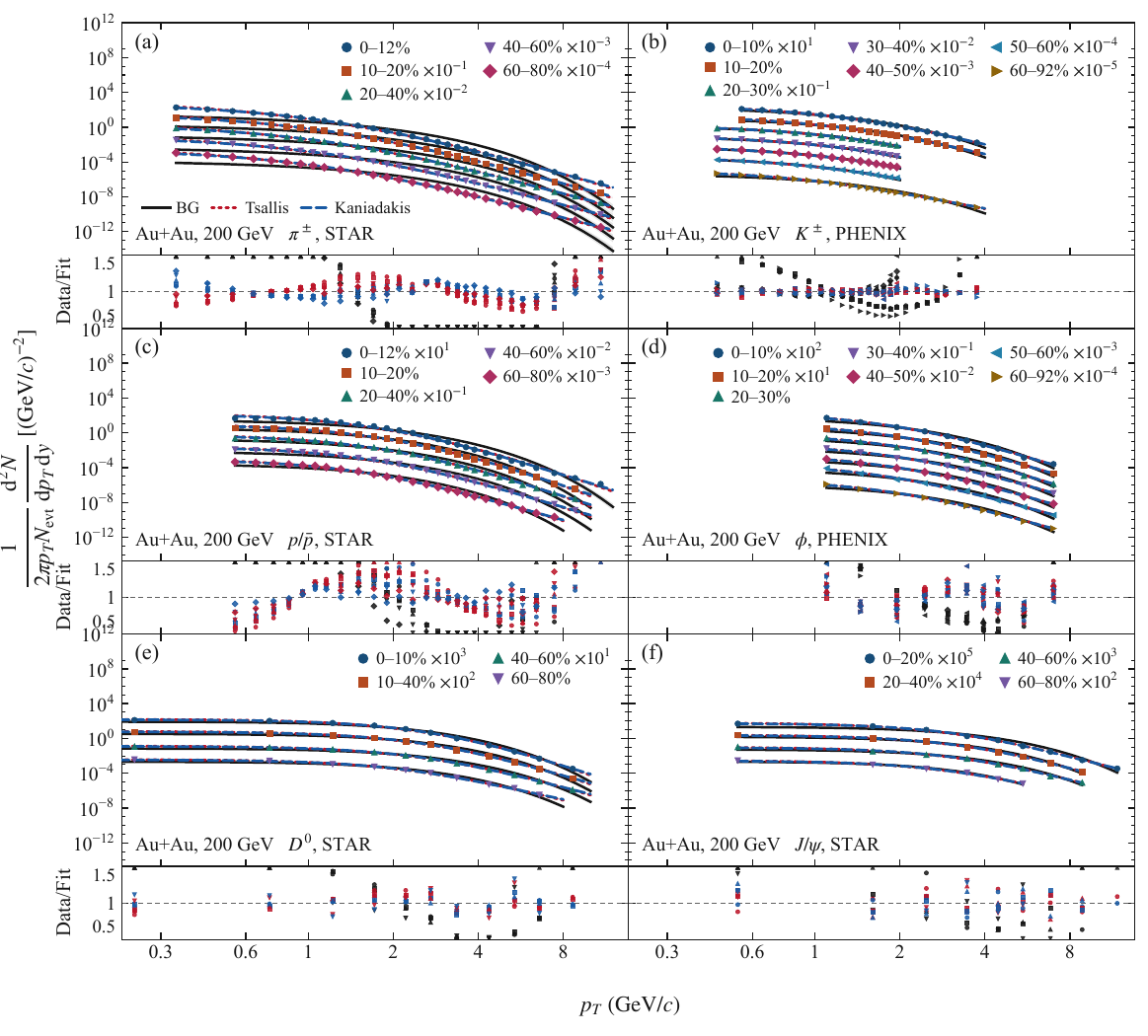}}
\caption{Au+Au spectra at \(\snn=200\GeV\). The \(\pi^\pm\) and \(p/\bar p\) data are from STAR \cite{star200hard}. Charged kaons use PHENIX measurements \cite{phenix200a,phenix200b}, and the \(\phi(1020)\) data are from PHENIX \cite{phenixphi}. The \(D^0\) and inclusive \(J/\psi\) spectra are from STAR \cite{starD,starJ}. The data retain their species-specific centrality classes and rapidity acceptances. The upper panels show invariant yields per event. The powers of ten in the centrality keys scale the yields and cancel in the \(\datafit\) panels.}
\label{fig:au}
\end{figure}

\begin{figure}[!tp]
\centering
\makebox[\textwidth][c]{\includegraphics[width=1.12\textwidth,height=.77\textheight,keepaspectratio]{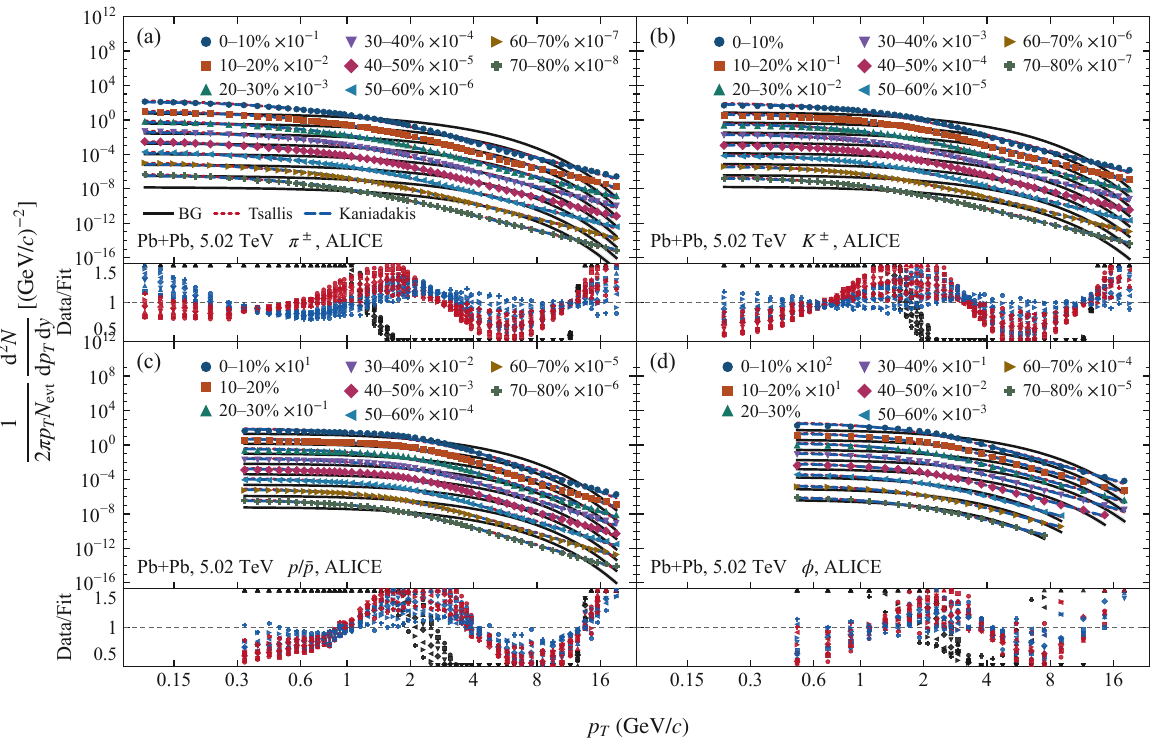}}
\caption{ALICE \(\pi^\pm\), \(K^\pm\), \(p/\bar p\) and \(\phi(1020)\) spectra in Pb+Pb at \(\snn=5.02\TeV\). The charged-hadron data are from Ref.~\cite{alice502light} and the \(\phi\) data from Ref.~\cite{alice502phi}. The spectra are shown in eight consecutive 10-percentage-point classes through \(80\%\). For the charged-hadron set, \(0\)--\(10\%\) was formed by combining the two published classes in that interval with event weights. All panels use the same invariant-yield scale. The centrality keys give the multiplicative offsets for the upper panels.}
\label{fig:pblight}
\end{figure}

\begin{figure}[!tp]
\centering
\makebox[\textwidth][c]{\includegraphics[width=1.12\textwidth,height=.77\textheight,keepaspectratio]{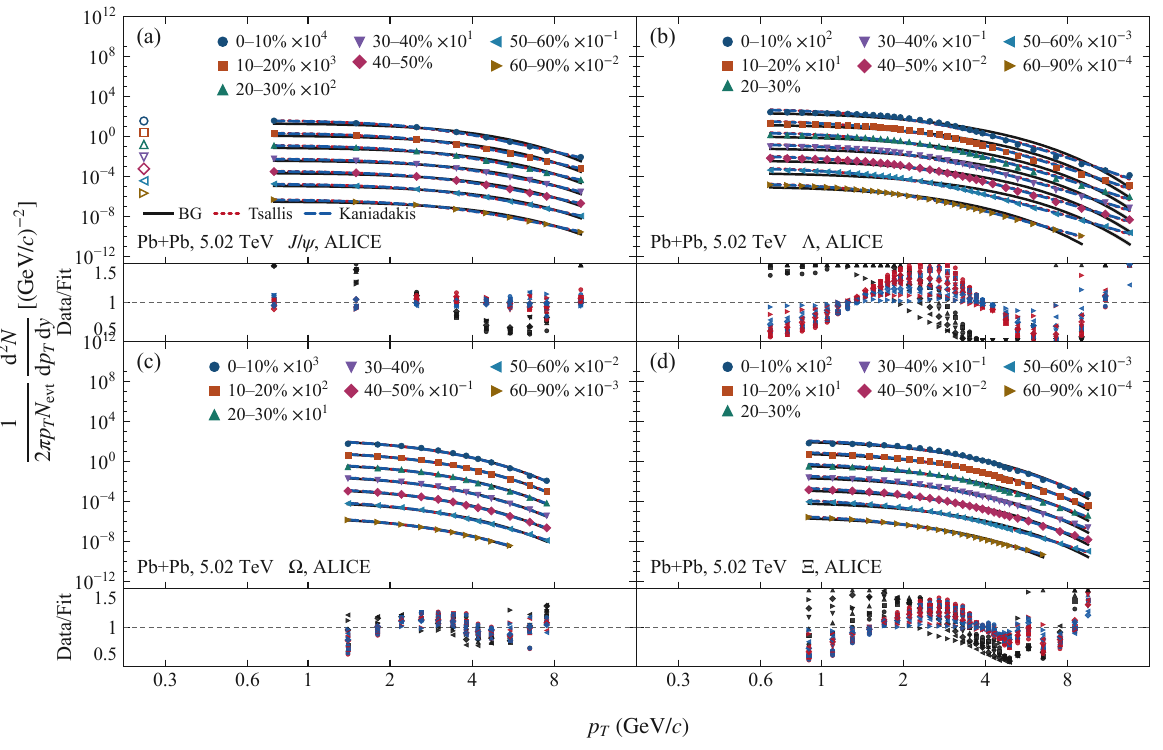}}
\caption{ALICE inclusive \(J/\psi\) at forward rapidity and \(\Lambda\), \(\Omega\) and \(\Xi\) at midrapidity in Pb+Pb at \(\snn=5.02\TeV\) \cite{aliceJ,aliceStrange}. The common displayed centrality sequence uses 10-percentage-point classes through \(60\%\), followed by \(60\)--\(90\%\). For the strange baryons the latter combines the constituent published classes. All panels use the same invariant-yield scale, with multiplicative offsets given in the centrality keys. Open \(J/\psi\) markers at \(\pt<0.5\GeVc\) indicate measured points outside the fit.}
\label{fig:pbother}
\end{figure}

The analysis uses 77 \(pp\), 1,068 Au+Au and 219 Pb+Pb spectrum selections, comprising 27,978 fitted points. Each spectrum is specified by the hadron species, collision energy, rapidity and event class. Complete point errors are available for 667 spectra. For the remaining 697, the scatter is inferred (appendix~\ref{app:fits}). Figures~\ref{fig:pp}--\ref{fig:pbother} show 108 spectra and their posterior median curves.

The LHC \(pp\) spectra in figure~\ref{fig:pp} extend into the power-law region. BG leaves systematic departures from unity in the data-to-fit ratios, which are smaller for both deformations. The measurements in the lowest-energy panel have shorter momentum spans for some species. The \(63\GeV\) \(\phi\) spectrum, for instance, contains only four points and constrains the deformation weakly even when the curve follows the measured yields.

For Au+Au at \(200\GeV\), the STAR pion and proton spectra show large BG residuals over part of the fitted range (figure~\ref{fig:au}). The PHENIX charged-kaon and \(\phi\) spectra and the STAR charm spectra cover different portions of the change in slope. Where the measured interval is short, the three fits can all lie within the displayed ratio band. The \(D^0\) and inclusive \(J/\psi\) parameters are most weakly constrained in selections with few points carrying information on the curvature.

At \(10\)--\(20\%\) centrality in Pb+Pb at \(5.02\TeV\), the ALICE pion, kaon and proton spectra extend to about \(19\GeVc\). For many of the Pb+Pb spectra, the Kaniadakis ratios vary less through the crossover than the Tsallis ratios. Several peripheral spectra reverse that ordering (figure~\ref{fig:pblight}). The shorter \(\Omega\) spectra give a smaller deformation and less separation between the fitted curves. The forward \(J/\psi\) fits use points from \(0.5\GeVc\) upward, with the lower-momentum data shown in figure~\ref{fig:pbother}.

Across the three systems, the deformed kernels reduce the large BG residuals most clearly in spectra with extended momentum coverage.

\FloatBarrier

\subsection{AICc by collision system and momentum range}\label{sec:benchmark}

Table~\ref{tab:aiccwindows} summarizes all 1,351 selections for which the three AICc scores are defined. Negative values of \(\Delta_{Kq}=\aicc_\kappa-\aicc_q\) favor Kaniadakis and positive values favor Tsallis (appendix~\ref{app:diagnostics}). Over the full fitted ranges, \(\kappa\) leads \(q\) by at least two units in 19 \(pp\), 166 Au+Au and 138 Pb+Pb selections. The reverse ordering occurs in 33, 353 and 33, respectively. The Pb+Pb sample has a median \(\Delta_{Kq}\) of \(-7.6\), compared with \(0.7\) in \(pp\) and a median near zero in Au+Au. The \(q\) and \(\kappa\) fits both improve on BG in most selections within each system.

The Au+Au sample contains 783 spectra ending at or below \(3\GeVc\), with 23 favoring \(\kappa\), 313 favoring \(q\) and 447 having \(\lvert\Delta_{Kq}\rvert<2\). Of the 126 Au+Au spectra that extend beyond \(7\GeVc\), 80 favor \(\kappa\), 21 favor \(q\) and 25 fall within two units. In Pb+Pb, \(\kappa\) leads in 103 of the 129 spectra extending beyond \(10\GeVc\). In the corresponding \(pp\) group, \(q\) leads in 18 of 33 and \(\kappa\) in nine. These counts describe fit selections. A charge average and its charge-resolved inputs can share measurements. The long-range Au+Au result is concentrated in the 115 inferred-scatter selections, with 80 favoring Kaniadakis and 21 favoring Tsallis. All 11 long-range selections with reported errors fall within two AICc units. In Pb+Pb, 133 of the 138 Kaniadakis preferences use inferred scatter. With reported errors, five favor Kaniadakis and two favor Tsallis, and seventeen are within two units. Species and coverage vary across these groups. The comparisons that follow isolate the effects of weighting and momentum range for the same measurements.

\begin{table}[!ht]
\centering\small
\begin{tabular}{lcrrrrrc}
\toprule
System & \(p_{\mathrm T,\max}\) & \(N\) & \(\Delta_{Kq}\leq-2\) &
 \(\lvert\Delta_{Kq}\rvert<2\) & \(\Delta_{Kq}\geq2\) & Median \(\Delta_{Kq}\) & \(q/\kappa\) over BG \\
\midrule
\input{Manuscript_assets/aicc_system_window_rows.tex} 
\bottomrule
\end{tabular}
\caption{AICc comparison by collision system and highest fitted bin center \(p_{\mathrm T,\max}\), in \(\mathrm{GeV}/c\). Each system's four momentum groups partition its \emph{All} row. The middle counts compare \(\Delta_{Kq}=\aicc_\kappa-\aicc_q\). The last column gives the separate counts of \(q\) and \(\kappa\) fits with AICc at least two units below BG. Both likelihood conventions of appendix~\ref{app:fits} enter these descriptive counts.}
\label{tab:aiccwindows}
\end{table}

\begin{figure}[!tp]
\centering
\includegraphics[width=\textwidth,height=.72\textheight,keepaspectratio]{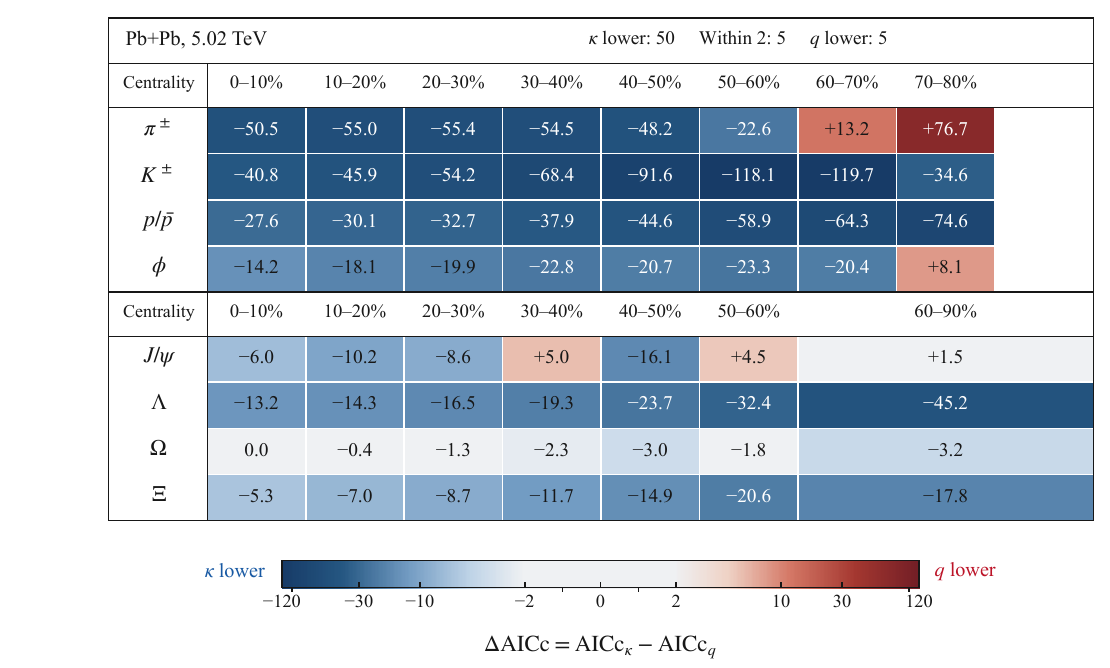}
\caption{Paired AICc differences \(\Delta_{Kq}=\aicc_\kappa-\aicc_q\) for the 60 ALICE Pb+Pb spectra at \(\snn=5.02\TeV\) from figures~\ref{fig:pblight} and \ref{fig:pbother}. Each cell compares the kernels on the same fitted points. Negative values favor Kaniadakis and positive values favor Tsallis. The counts use the two-unit margin of table~\ref{tab:aicc}.}
\label{fig:pbaicc}
\end{figure}

For 60 digitized ALICE Pb+Pb selections with inferred scatter at \(\snn=5.02\TeV\), table~\ref{tab:aicc} and figure~\ref{fig:pbaicc} show how the comparison varies with hadron species and centrality. The fitted spectra are displayed in figures~\ref{fig:pblight} and \ref{fig:pbother}. Kaniadakis has an AICc at least two units lower than BG in 57 spectra and lower than Tsallis by that margin in 50. Five favor Tsallis by at least two units, and five have \(\lvert\Delta_{Kq}\rvert<2\). The median \(\Delta_{Kq}\) is \(-20.1\). The two deformation models have the same parameter count, so these differences follow from the log residuals on the fitted points (eq.~\eqref{eq:aicdiff}). Every displayed \(K^\pm\), \(p/\bar p\), \(\Lambda\) and \(\Xi\) spectrum favors Kaniadakis by the two-unit criterion.

\begin{table}[!tp]
\centering\small
\begin{tabular}{lrrrrrr}
\toprule
Hadron & \(N\) & \(\Delta_{Kq}\leq-2\) & \(\lvert\Delta_{Kq}\rvert<2\) & \(\Delta_{Kq}\geq2\)
       & Median \(\Delta_{Kq}\) & \(\kappa\) over BG \\
\midrule
\input{Manuscript_assets/aicc_rows.tex} 
\bottomrule
\end{tabular}
\caption{AICc comparison on 60 matched ALICE spectra for Pb+Pb at \(5.02\TeV\) \cite{alice502light,alice502phi,aliceJ,aliceStrange}. Fits use digitized points and inferred common log scatter. Counts are grouped by \(\Delta_{Kq}=\aicc_\kappa-\aicc_q\). The final column gives the number with \(\aicc_\kappa-\aicc_{\mathrm{BG}}\leq-2\).}
\label{tab:aicc}
\end{table}

For pions, \(\Delta_{Kq}\) becomes positive in the \(60\)--\(70\%\) and \(70\)--\(80\%\) bins, reaching \(+13.2\) and \(+76.7\), respectively. Tsallis also has the lower AICc for \(\phi\) in \(70\)--\(80\%\) and inclusive \(J/\psi\) in \(30\)--\(40\%\) and \(50\)--\(60\%\). Four of the seven \(\Omega\) spectra and one \(J/\psi\) spectrum have differences within two units. The three spectra with \(\aicc_\kappa-\aicc_{\mathrm{BG}}>-2\) are all \(\Omega\) spectra. Two of them favor BG by at least two units. In the \(0\)--\(10\%\) \(\Omega\) spectrum, both deformed fits reach the BG likelihood to numerical precision and AICc favors the exponential through its lower parameter count. A joint assessment across centralities would also need to account for correlated systematics.

For the six ALICE prompt-\(D\) spectra at the same energy \cite{aliceD}, both deformations lower \(\chi^2/\mathrm{ndf}\) substantially relative to BG (table~\ref{tab:chi}). Kaniadakis gives the lower value for both \(D^0\) spectra and for the central \(D^+\) spectrum. Tsallis gives the lower value for the other three prompt-\(D\) spectra. Some values are as low as \(0.26\)--\(0.30\). Their calibration depends on how the point errors and their correlations are treated. The diagonal ratios serve as descriptive comparisons on these fixed points.

\begin{table}[!tp]
\centering\small
\begin{tabular}{llcrrrr}
\toprule
Hadron & Centrality & \(\pt\) (\(\mathrm{GeV}/c\)) & \(n\) & BG & Tsallis & Kaniadakis \\
\midrule
\input{Manuscript_assets/chi_rows.tex} 
\bottomrule
\end{tabular}
\caption{Diagonal \(\chi^2/\mathrm{ndf}\), defined in eq.~\eqref{eq:chi}, for the six prompt-\(D\) spectra with reported errors in Pb+Pb at \(5.02\TeV\). The measurements are from ALICE \cite{aliceD}. The momentum ranges are given by the fitted bin centers.}
\label{tab:chi}
\end{table}

\FloatBarrier
The ALICE numerical tables allow separate checks of digitization and experimental weighting. They cover \(\pi^\pm\), \(K^\pm\) and \(p/\bar p\) in all ten published Pb+Pb centralities and inelastic \(pp\) at \(5.02\TeV\) \cite{alice502light,hepdataALICE502light}. Table~\ref{tab:officialweights} gives the Pb+Pb rankings for the four error treatments described in appendix~\ref{app:errors}.

\begin{table}[!ht]
\centering\small
\begin{tabular}{lcccc}
\toprule
Hadron & Statistical only & Diagonal combined & Coherent systematic & Inferred scatter \\
\midrule
\input{Manuscript_assets/official_weight_sensitivity_rows.tex} 
\bottomrule
\end{tabular}
\caption{Counts of the ten official ALICE Pb+Pb spectra per species at \(5.02\TeV\) \cite{hepdataALICE502light}. Each entry lists the numbers favoring Kaniadakis by at least two AICc units, lying within two units, and favoring Tsallis by at least two units, in that order.}
\label{tab:officialweights}
\end{table}

For the 21 spectra with identical nominal classes from \(10\)--\(20\%\) through \(70\)--\(80\%\) in the digitized benchmark, the largest absolute log difference between published and digitized yields after conversion is \(0.0354\). Under the same inferred-scatter likelihood, the largest shift in \(\Delta_{Kq}\) is \(3.12\) and all 21 spectra stay in their original two-unit categories.

The pion rankings depend on the weighting. Kaniadakis leads in seven of ten Pb+Pb classes with diagonal combined errors or inferred scatter, compared with four under statistical errors alone or the coherent systematic model. Each charged-kaon and proton spectrum retains its ranking across all four treatments. Kaniadakis leads in nine of the ten kaon spectra and all ten proton spectra. All three \(pp\) spectra favor Tsallis.

For some peripheral proton points, the combined relative uncertainty reaches \(0.79\). Replacing the first-order log error with the symmetric log half-width leaves the two-unit AICc categories unchanged in all 66 comparisons of Tsallis and Kaniadakis with statistical errors alone or diagonal combined errors.

\FloatBarrier

\subsection{High-\texorpdfstring{\(\pt\)}{pT} prediction from nested fit windows}\label{sec:holdout}

\begin{figure}[!tp]
\centering
\includegraphics[width=\textwidth,height=.70\textheight,keepaspectratio]{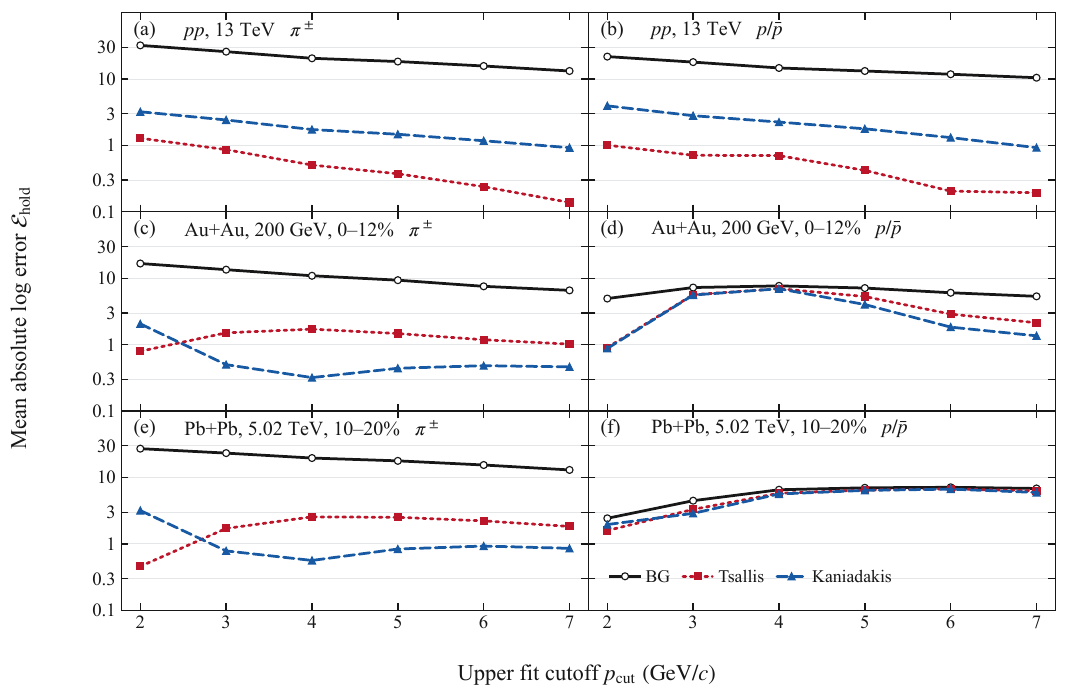}
\caption{Mean absolute log error (eq.~\eqref{eq:holdout}) for the fixed high-\(\pt\) holdout at \(\lvert y\rvert<0.5\). Each Au+Au spectrum \cite{star200hard} has three held-out points. Each \(pp\) \cite{alice13,hepdataALICE13} and Pb+Pb \cite{alice502light} spectrum has eleven. Smaller values indicate more accurate predictions.}
\label{fig:holdout}
\end{figure}

Figure~\ref{fig:holdout} compares high-\(\pt\) predictions for midrapidity \(\pi^\pm\) and \(p/\bar p\) spectra. The measurements come from ALICE for \(pp\) at \(13\TeV\) \cite{alice13,hepdataALICE13}, STAR for \(0\)--\(12\%\) Au+Au at \(\snn=200\GeV\) \cite{star200hard} and ALICE for \(10\)--\(20\%\) Pb+Pb at \(\snn=5.02\TeV\) \cite{alice502light}. The figure shows the mean absolute log error for the same bins above \(7\GeVc\) as the upper fit cutoff \(p_{\mathrm{cut}}\) increases from \(2\) to \(7\GeVc\) (appendix~\ref{app:holdout}).

Tsallis gives smaller errors for both \(pp\) spectra at all six cutoffs, including when a common scatter is inferred. For both nuclear pion spectra Tsallis leads at the \(2\GeVc\) cutoff and Kaniadakis leads from \(3\) through \(7\GeVc\). At the final cutoff the Kaniadakis and Tsallis errors are \(0.46\) and \(1.02\) in Au+Au and \(0.86\) and \(1.83\) in Pb+Pb, respectively. Here the collision system, energy and error treatment vary together.

\begin{figure}[!ht]
\centering
\makebox[\textwidth][c]{\includegraphics[width=1.10\textwidth]{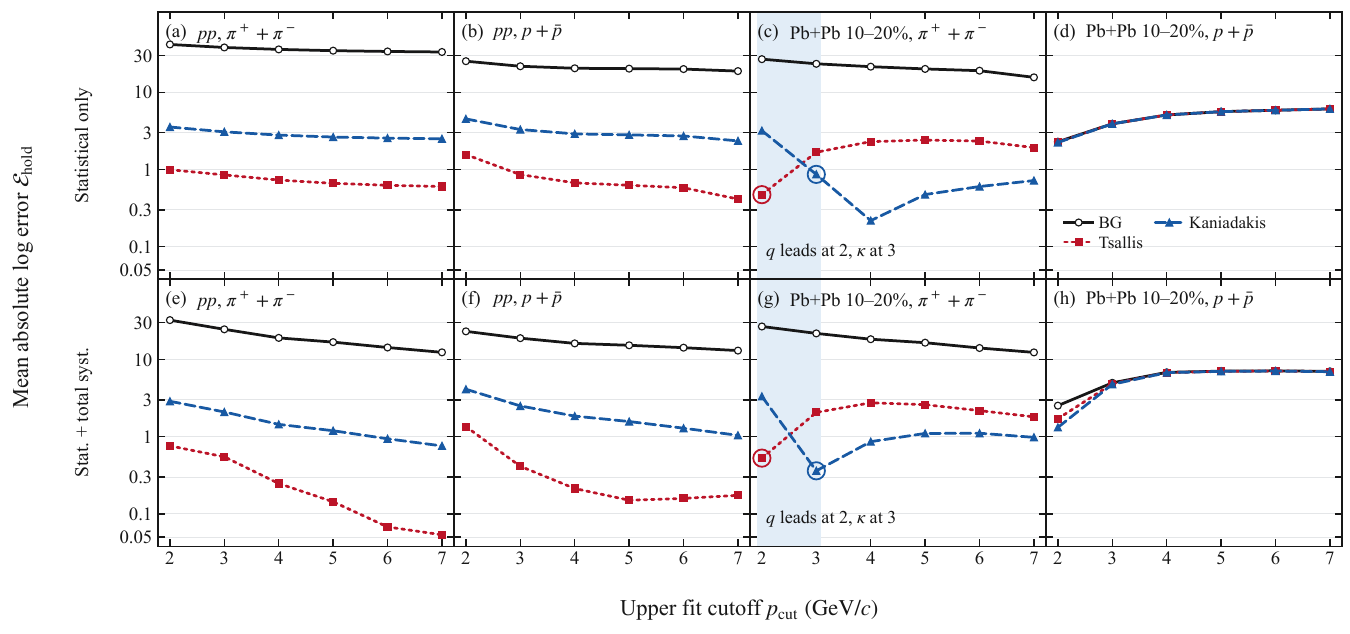}}
\caption{Same-energy ALICE comparison of the fixed high-\(\pt\) holdout at \(5.02\TeV\) for charged-pion and proton-plus-antiproton spectra at \(\lvert y\rvert<0.5\) in inelastic \(pp\) and \(10\)--\(20\%\) Pb+Pb. The mean absolute log error (eq.~\eqref{eq:holdout}) is evaluated on the same 11 held-out points with \(\pt>7\GeVc\) per spectrum at every fit cutoff. The upper row shows results with statistical errors alone and the lower row with diagonal combined errors (appendix~\ref{app:holdout}). With either weighting, Tsallis has the smaller error for Pb+Pb pions at the \(2\GeVc\) fit cutoff, and Kaniadakis first has the smaller error at the \(3\GeVc\) cutoff. For the Pb+Pb pion holdout restricted to \(7<\pt\leq11\GeVc\), the first fit cutoff favoring Kaniadakis is \(4\GeVc\) with statistical uncertainties alone and \(3\GeVc\) with combined uncertainties. The numerical data are from ALICE HEPData record 104923, tables 1, 2, 5 and 6 \cite{alice502light,hepdataALICE502light}.}
\label{fig:aliceholdout}
\end{figure}

At \(5.02\TeV\), the ALICE measurements in inelastic \(pp\) and \(10\)--\(20\%\) Pb+Pb have identical bin edges for each species at \(\lvert y\rvert<0.5\). Table~\ref{tab:alicecheck} and figure~\ref{fig:aliceholdout} compare the predictions at this common energy. The Pb+Pb measurements are the same as in figure~\ref{fig:holdout}, where the yields were digitized. The comparison here uses the published numerical yields and point errors from HEPData record 104923, tables 1 and 2 for \(\pi^\pm\) and tables 5 and 6 for \(p/\bar p\) \cite{alice502light,hepdataALICE502light}. The pion comparison extends to all ten published Pb+Pb centralities.

\begin{table}[!tp]
\centering\small
\setlength{\tabcolsep}{2.7pt}
\begin{tabular}{llrrrrrrrrrrrrr}
\toprule
 & & \multicolumn{2}{c}{\(2\)} & \multicolumn{2}{c}{\(3\)} &
 \multicolumn{2}{c}{\(4\)} & \multicolumn{2}{c}{\(5\)} &
 \multicolumn{2}{c}{\(6\)} & \multicolumn{3}{c}{\(7\)} \\
\cmidrule(lr){3-4}\cmidrule(lr){5-6}\cmidrule(lr){7-8}\cmidrule(lr){9-10}\cmidrule(lr){11-12}\cmidrule(lr){13-15}
System & Hadron & \(q\) & \(\kappa\) & \(q\) & \(\kappa\) & \(q\) & \(\kappa\) & \(q\) & \(\kappa\) & \(q\) & \(\kappa\) & \(q\) & \(\kappa\) & BG \\
\midrule
\input{Manuscript_assets/alice502_matched_rows.tex} 
\bottomrule
\end{tabular}
\caption{Mean absolute log error on the 11 fixed held-out ALICE points above \(7\GeVc\) per spectrum at \(5.02\TeV\), using HEPData record 104923 \cite{hepdataALICE502light}. Column groups give the upper fit cutoff \(p_{\mathrm{cut}}\) in \(\mathrm{GeV}/c\). The first block uses combined errors and the second uses statistical errors alone. BG is shown at the final cutoff.}
\label{tab:alicecheck}
\end{table}

\FloatBarrier

\FloatBarrier

At \(p_{\mathrm{cut}}=2\GeVc\), Tsallis has the smaller pion prediction error in both \(pp\) and Pb+Pb, and the Kaniadakis median curves overpredict all held-out pion yields (figure~\ref{fig:aliceholdout}). The Tsallis and Kaniadakis logarithms depart from the BG form at quadratic and cubic order, respectively (eqs.~\eqref{eq:expansionq} and~\eqref{eq:expansions}). They therefore link the curvature measured in a short, soft fit window to the high-\(\pt\) tail in different ways.

\begin{figure}[!ht]
\centering
\includegraphics[width=\textwidth]{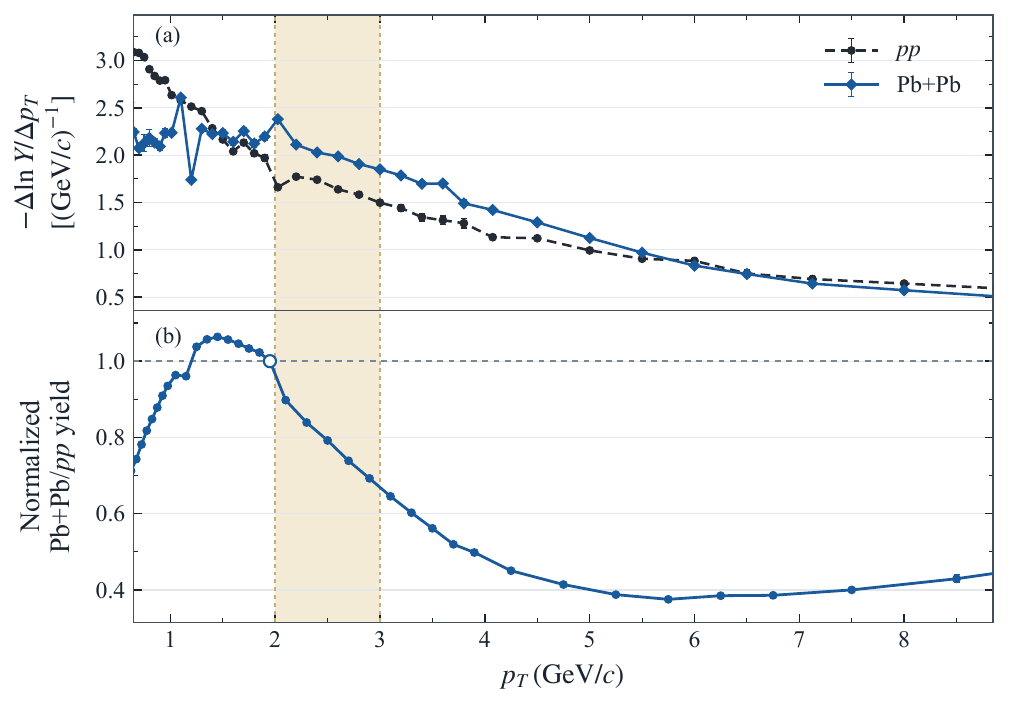}
\caption{Local slopes (upper panel) and normalized Pb+Pb-to-\(pp\) yield ratio (lower panel) for \(\pi^++\pi^-\) in inelastic \(pp\) and \(10\)--\(20\%\) Pb+Pb at \(5.02\TeV\) and \(\lvert y\rvert<0.5\). The slopes are shown midway between adjacent bin centers. The open marker shows the normalization at \(1.95\GeVc\). Shading marks the \(2\)--\(3\GeVc\) interval added when the fit cutoff is raised. Bars show statistical uncertainties (appendix~\ref{app:slopes}). Data are from ALICE HEPData record 104923, tables 1 and 2 \cite{alice502light,hepdataALICE502light}.}
\label{fig:alicepionshape}
\end{figure}

In \(pp\), the Kaniadakis curves continue to overpredict the held-out yields at every cutoff. The fitted median \(\kappa\) exceeds the fitted median \(q-1\) under both error treatments, giving Kaniadakis the smaller asymptotic power-law index. The slower falloff is consistent with the larger holdout error. Tsallis retains the smaller error for both \(pp\) pions and protons. Figure~\ref{fig:alicepionshape} shows how the measured pion spectra differ in the interval that enters the fit as the cutoff is raised.

\FloatBarrier

The Pb+Pb pion spectrum is steeper than the \(pp\) spectrum in the added interval. Between the measured centers at \(1.95\) and \(2.90\GeVc\), the mean negative logarithmic slopes are \(2.07\,(\mathrm{GeV}/c)^{-1}\) in Pb+Pb and \(1.68\,(\mathrm{GeV}/c)^{-1}\) in \(pp\). The normalized yield ratio falls from unity to \(0.69\) over the same range. With the combined errors, adding the intermediate-\(\pt\) points lowers the median deformation \(\kappa\) from \(0.230\) to \(0.165\) in Pb+Pb and from \(0.240\) to \(0.220\) in \(pp\). The steeper Kaniadakis tail reduces the Pb+Pb overprediction, while the Tsallis curve falls below all eleven held-out yields. At the \(3\GeVc\) cutoff the mean absolute log errors for Kaniadakis and Tsallis are \(0.36\) and \(2.06\), respectively, with the combined errors, and \(0.87\) and \(1.68\) with statistical errors alone. Kaniadakis retains the smaller error through the \(7\GeVc\) cutoff. This gives Kaniadakis a relative predictive advantage for the selected Pb+Pb pion spectrum over this range of fit cutoffs.

For the full holdout, Tsallis has the smaller error at the \(2\GeVc\) cutoff in all ten Pb+Pb pion classes under both weightings. Kaniadakis first leads at \(3\GeVc\) in the three classes through \(20\%\) centrality. In \(20\)--\(40\%\), the first preference moves to \(4\GeVc\) with statistical errors alone, while the combined-error results still favor Kaniadakis at \(3\GeVc\). At \(70\)--\(80\%\) and \(80\)--\(90\%\), Tsallis has the smaller error at every cutoff under either weighting. The restricted holdout can delay the reversal, including for the \(10\)--\(20\%\) statistical-only fit. These comparisons refer to the tested cutoff grid (table~\ref{tab:centralhold}).

\begin{table}[!ht]
\centering\small
\begin{tabular}{lrrrrrr}
\toprule
 & \multicolumn{2}{c}{Statistical only} & \multicolumn{2}{c}{Diagonal combined} &
 \multicolumn{2}{c}{68\% coverage at cutoff 7} \\
\cmidrule(lr){2-3}\cmidrule(lr){4-5}\cmidrule(lr){6-7}
Centrality & Full & Restricted & Full & Restricted & Statistical & Combined \\
\midrule
\input{Manuscript_assets/pion_centralities_holdout_rows.tex} 
\bottomrule
\end{tabular}
\caption{First upper fit cutoff in \(\mathrm{GeV}/c\) at which the Kaniadakis mean absolute log error is more than \(0.03\) below the Tsallis error for ALICE Pb+Pb pions at \(5.02\TeV\). The \(0.03\) margin is a descriptive tolerance on the error score. At zero margin only the \(40\)--\(50\%\) full-holdout entry with combined errors changes, from \(4\) to \(3\GeVc\). Full and restricted refer to \(\pt>7\GeVc\) and \(7<\pt\leq11\GeVc\), respectively. A dash indicates no such cutoff. The final columns give covered bin counts for Tsallis and Kaniadakis within their pointwise 68\% posterior predictive intervals on the 11 full holdout points.}
\label{tab:centralhold}
\end{table}

At \(p_{\mathrm{cut}}=7\GeVc\) neither model covers any of the eleven held-out yields in each Pb+Pb pion class through \(20\%\), under either diagonal weighting, using the nominal pointwise 68\% predictive intervals. The Pb+Pb proton errors are about \(6.11\) with statistical errors alone and \(7\) with diagonal combined errors. The coverage counts describe these bins under the stated observation model. They point to a mismatch between the measured tails and the extrapolations even where the relative ranking is clear.

\FloatBarrier
\subsection{Local inverse slope as a discriminator}\label{sec:inverse}

For the spectrum divided by \(g\), define the local inverse slope
\begin{equation}
 T_{\rm loc}(E)=\left[-\frac{\mathrm{d}\ln F}{\mathrm{d}E}\right]^{-1},\qquad E=E_{\rm T}.
\end{equation}
The three forms give
\begin{equation}
 T_{\rm loc}^{\rm BG}=T_{\rm BG},\qquad
 T_{\rm loc}^{q}=T_q+(q-1)E,\qquad
 T_{\rm loc}^{\kappa}=\sqrt{T_\kappa^2+\kappa^2E^2}.
\label{eq:inverse}
\end{equation}
The Tsallis inverse slope rises at constant rate \(q-1\). The rate for Kaniadakis rises from zero toward \(\kappa\), with
\begin{equation}
 \frac{\mathrm{d}T_{\rm loc}^{\kappa}}{\mathrm{d}E}
     =\frac{\kappa^2E}{\sqrt{T_\kappa^2+\kappa^2E^2}},\qquad
 \frac{\mathrm{d}^2T_{\rm loc}^{\kappa}}{\mathrm{d}E^2}
     =\frac{\kappa^2T_\kappa^2}{(T_\kappa^2+\kappa^2E^2)^{3/2}}.
\end{equation}
This convexity vanishes for BG and Tsallis. At equal asymptotic indices and a common local slope at \(E_*>0\), eq.~\eqref{eq:inverse} gives \(T_\kappa^2=T_q^2+2T_q(q-1)E_*\). Thus different effective temperatures can describe the same finite-energy slope.

\begin{figure}[!ht]
\centering
\includegraphics[width=\textwidth]{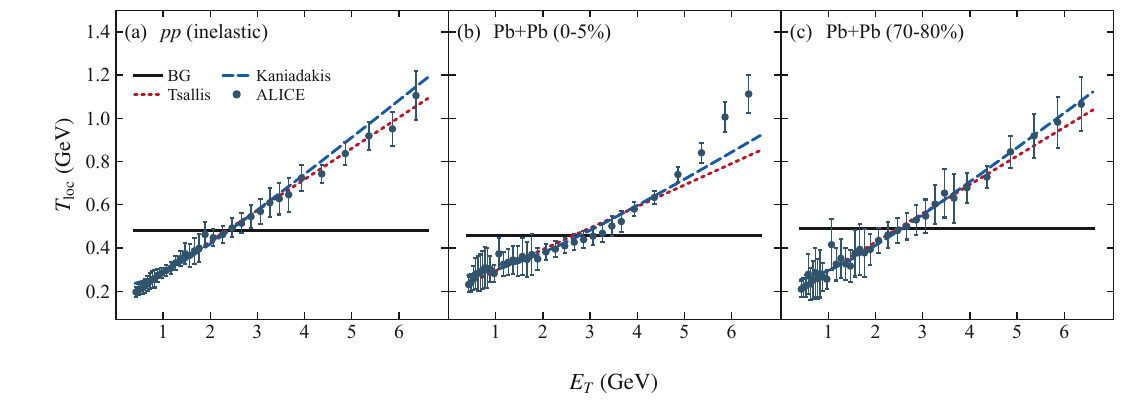}
\caption{Local inverse slopes of charged-pion spectra in inelastic \(pp\) and two Pb+Pb centralities at \(5.02\TeV\), using ALICE HEPData 104923 \cite{hepdataALICE502light}. The \(p_T\) centers used lie between \(0.5\) and \(7\GeVc\). Points show the measured inverse slopes after removal of \(g=\pt\), with combined statistical and systematic uncertainties. Curves show the continuous \(T_{\rm loc}\) of eq.~\eqref{eq:inverse}.}
\label{fig:inverseslope}
\end{figure}

Figure~\ref{fig:inverseslope} compares the local inverse slopes of charged pions in \(pp\), central Pb+Pb and peripheral Pb+Pb at \(5.02\TeV\). The slope representation displays the same shape information as the log-yield fit with the normalization profiled out (appendix~\ref{app:slopes}).

Under the diagonal combined-error model, the slope-space quadratic residual sums for Tsallis and Kaniadakis are \(28\) and \(278\) in \(pp\), \(553\) and \(228\) in \(0\)--\(5\%\) Pb+Pb, and \(18\) and \(31\) in \(70\)--\(80\%\) Pb+Pb. Statistical-only and coherent systematic assumptions preserve the orderings in this matched window. For \(0\)--\(5\%\) Pb+Pb the convex form reduces the residual, but its sum of \(228\) for 35 slope differences and two shape parameters remains large under the assumed covariance. The comparison identifies a relative shape preference. Relating the measured spectrum to collective expansion and parton energy loss requires a dynamical description \cite{alice502light,blast,dong}.

\FloatBarrier
\subsection{Posterior dependence and matched momentum coverage}\label{sec:parameters}

\begin{figure}[!ht]
\centering
\includegraphics[width=\textwidth]{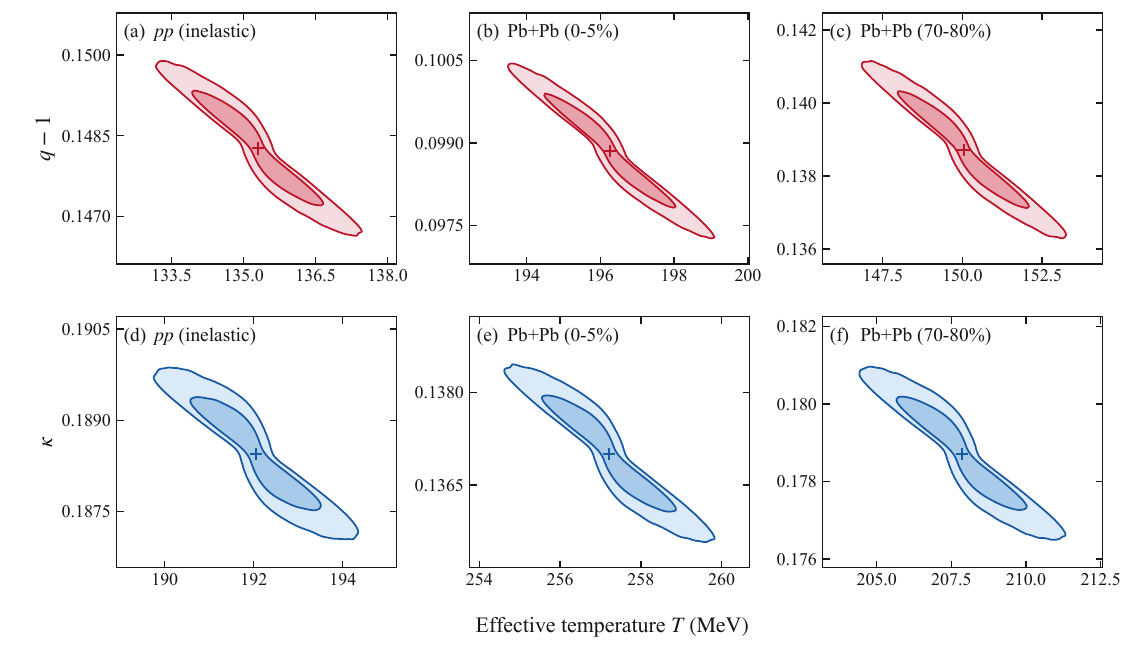}
\caption{Joint posteriors of the effective temperature and deformation for the ALICE charged-pion spectra in inelastic \(pp\), \(0\)--\(5\%\) Pb+Pb and \(70\)--\(80\%\) Pb+Pb at \(5.02\TeV\). The fits use all published bins through \(7\GeVc\) and diagonal combined point errors. Contours enclose approximately 68\% and 95\% of the estimated joint posterior density. Crosses mark marginal medians.}
\label{fig:joint}
\end{figure}

Figure~\ref{fig:joint} shows strong compensation between \(T\) and deformation for the same three pion selections fitted through \(7\GeVc\), using diagonal combined point errors. The posterior correlations range from about \(-0.94\) to \(-0.91\) for Tsallis and from \(-0.88\) to \(-0.82\) for Kaniadakis. The alternative deformation prior in appendix~\ref{app:fits} changes the mean absolute log error by less than \(0.01\) for the tested \(2\), \(3\) and \(7\GeVc\) cutoffs in \(pp\) and \(0\)--\(5\%\), \(10\)--\(20\%\) and \(70\)--\(80\%\) Pb+Pb. The predictive ranking in this subset is unchanged.

\FloatBarrier
The apparent energy dependence of the deformation parameters is sensitive to momentum coverage. Table~\ref{tab:matchedenergy} compares \(10\)--\(20\%\) Pb+Pb spectra at \(2.76\) and \(5.02\TeV\) in the same rapidity interval, \(\lvert y\rvert<0.5\) \cite{hepdataALICE502light,alice276soft,alice276phi,alice502phi}. In the full windows, the charged-kaon \(\kappa\) shifts from \(0.077\) to \(0.166\), and the proton \(\kappa\) from \(0.014\) to \(0.127\). In the matched windows those shifts shrink to \(0.077\) versus \(0.072\) for kaons and \(0.014\) versus \(0.019\) for protons, with overlapping intervals (appendix~\ref{app:windows}). Momentum coverage accounts for much of the difference under this common fit procedure. The fitted \(\phi\) deformation changes little under either window selection.

\begin{table}[!ht]
\centering\small
\begin{tabular}{lccrrrr}
\toprule
 & & & \multicolumn{2}{c}{\(q-1\)} & \multicolumn{2}{c}{\(\kappa\)} \\
\cmidrule(lr){4-5}\cmidrule(lr){6-7}
Hadron & Window \((\mathrm{GeV}/c)\) & \(n\) & \(2.76\TeV\) & \(5.02\TeV\) & \(2.76\TeV\) & \(5.02\TeV\) \\
\midrule
\input{Manuscript_assets/matched_window_rows.tex} 
\bottomrule
\end{tabular}
\caption{Refits of the \(10\)--\(20\%\) Pb+Pb spectra over common \(p_T\) windows. Bin numbers \(n\) are ordered \(2.76/5.02\TeV\). Entries give medians and marginal 68\% intervals.}
\label{tab:matchedenergy}
\end{table}

\clearpage
\section{Conclusions and outlook}\label{sec:outlook}

The linear Tsallis and convex Kaniadakis inverse slopes give distinct descriptions of the measured crossover after the common kinematic factor is removed. In the three official pion selections used for the slope comparison, Kaniadakis gives the smaller residual in central Pb+Pb and Tsallis gives the smaller residual in \(pp\) and peripheral Pb+Pb. The slope representation expresses the same fit information as the log-yield comparison with normalization profiled out.

On the fixed high-\(\pt\) holdout at \(5.02\TeV\), the relative pion ranking reverses when intermediate-momentum bins enter the fit for the central Pb+Pb classes. The first favorable cutoff depends on the centrality and error treatment. Tsallis retains the smaller errors for the selected \(pp\) spectra and the two most peripheral Pb+Pb pion classes. The limited predictive coverage bounds the claim to relative performance on these bins.

The official-data AICc comparison shows sensitivity to experimental weighting in Pb+Pb pions and stable rankings in the tested kaon and proton spectra. Matching the \(2.76\)- and \(5.02\)-TeV momentum windows substantially reduces the difference between the fitted kaon and proton deformations. These results constrain the empirical crossover shapes for specified measurements and fit windows. A low-\(\pt\) blast-wave comparison and a hard-production model, fitted with experimental covariance information, would help connect shape differences to production mechanisms \cite{blast,tang}.

\acknowledgments

Ke-Ming Shen thanks Si-Qi Yin for helpful discussions. This work was supported by the National Natural Science Foundation of China (NSFC) under Grant No.~12535010 and in part by the Innovative Platform for Quark Matter Science and Advanced Detection Technology funded under the Ministry of Education's \textquotedblleft Two-New\textquotedblright{} Initiative (No.~QLPL2026P01).

\section*{Data Availability Statement}

Experimental sources are cited in the text and figure captions. The ALICE numerical data are in HEPData record 104923 (tables 1--6) for \(5.02\TeV\) \cite{hepdataALICE502light}, record 100303 for \(13\TeV\) light hadrons \cite{hepdataALICE13}, and record 127979 for prompt \(D\) mesons \cite{hepdataALICEPromptD}.

\section*{Conflict of interest}

The authors declare no known competing financial interests or personal relationships that could have appeared to influence the work reported in this paper.

\clearpage
\appendix

\section{Fitting procedures and uncertainty analysis}\label{app:methods}

\subsection{Likelihood and posterior inference}\label{app:fits}

Within each spectrum, all three fits use the same points and likelihood. We evaluate the kernels at the reported momenta or, if only edges are given, at the arithmetic bin centers.

The yields span many orders of magnitude. For the log residuals \(r_i=\ln y_i-\ln y_M(p_{\mathrm T,i})\), the independent Gaussian likelihood with widths \(s_i\) is
\begin{equation}
\ln L=-\frac12\sum_{i=1}^n\left[\frac{r_i^2}{s_i^2}+\ln(2\pi s_i^2)\right].
\label{eq:like}
\end{equation}
With complete point errors we use \(s_i\simeq\sigma_i/y_i\), a first-order approximation valid for small relative errors. Otherwise, we infer a common scatter \(s_i=\tau\) for each spectrum and model. This gives equal weights in log yield and allows \(\tau\) to absorb both experimental uncertainty and model discrepancy. Appendix~\ref{app:errors} tests departures from bin independence.

We use uniform priors on \(\ln(T/1\GeV)\) for \(T\in[0.005,50]\GeV\) and on \(q-1\) and \(\kappa\) over \([0,0.49999]\). We adopt a flat reference prior on \(\ln A\) and a log-uniform prior on \(\tau\in[10^{-4},10]\) when the scatter is fitted. We integrate out the normalization and any unknown scatter analytically and evaluate the remaining posterior on refined nonuniform grids. Scrambled Sobol samples give the yield quantiles, which we check with an independent scramble.

The curves in figures~\ref{fig:pp}--\ref{fig:pbother} show pointwise posterior medians, which also enter the data-to-fit ratios. The bands and marginal parameter intervals span the 16th to 84th percentiles. Figure~\ref{fig:joint} specifies the joint credible regions.

To check prior sensitivity, we replace the uniform prior on \(z=q-1\) or \(\kappa\) by a uniform prior on \(z^2\) over the corresponding support, reweighting the same joint posterior.

\subsection{Experimental uncertainties and correlations}\label{app:errors}

We compare four error treatments for the ALICE Pb+Pb spectra in table~\ref{tab:officialweights} and their \(pp\) counterparts. The two diagonal models use statistical errors alone or statistical and total systematic errors added in quadrature. A third model assumes a coherent systematic shift across momentum bins, giving the log-yield covariance
\begin{equation}
 C_{ij}=s_{{\rm stat},i}^2\delta_{ij}+s_{{\rm syst},i}s_{{\rm syst},j},
 \qquad s_{{\rm stat},i}=\frac{\sigma_{{\rm stat},i}}{y_i},
 \qquad s_{{\rm syst},i}=\frac{\sigma_{{\rm syst},i}}{y_i}.
 \label{eq:covariance}
\end{equation}
The rank-one term models a common shift of the quoted systematic size. The fourth treatment infers the common scatter \(\tau\) as in appendix~\ref{app:fits}.

ALICE reports marginal uncertainties \cite{hepdataALICE502light}. The diagonal and coherent models therefore test two assumptions about correlations across momenta. The component uncorrelated across centralities enters only through the total systematic error and does not specify correlations across momenta. We compare rankings separately for each error model. At fixed covariance the noise normalization cancels in \(\Delta_{Kq}\).

For both diagonal models we also replace the first-order width by the symmetric log half-width \(\tfrac12\ln[(y_i+\sigma_i)/(y_i-\sigma_i)]\), keeping the log-yield central value and the Gaussian form of the likelihood fixed.

\subsection{Goodness of fit and model comparison}\label{app:diagnostics}

For spectra with complete point uncertainties \(\sigma_i\), we evaluate reduced \(\chi^2\) on the pointwise posterior median \(\widehat y_i\),
\begin{equation}
 \frac{\chi^2}{\mathrm{ndf}} =
 \frac{1}{n-d}\sum_i\left[
 \frac{\ln y_i-\ln\widehat{y}_i}{\sigma_i/y_i}\right]^2.
\label{eq:chi}
\end{equation}
Here the number of curve parameters is \(d=2\) for BG and \(d=3\) for Tsallis and Kaniadakis. This measure of the weighted residuals of the median curve can differ in calibration from minimized \(\chi^2\), particularly with correlated systematics.

We compute AICc from a separate likelihood maximization and include the finite-sample correction to AIC \cite{hurvich},
\begin{equation}
\aicc=-2\ln L_{\max}+2P+\frac{2P(P+1)}{n-P-1}.
\label{eq:aicc}
\end{equation}
We profile the normalization. With fixed point errors, the parameter count \(P\) is 2 for BG and 3 for each deformation. For unknown scatter we also profile \(\widehat{\tau}^2=\mathrm{RSS}_{\ln y}/n\), where \(\mathrm{RSS}_{\ln y}\) is the minimum sum of squared log residuals. The counts then rise to 3 and 4, respectively. The comparison includes the 1,351 spectra with \(n>P+1\) for all three models.

Tsallis and Kaniadakis have equal AICc penalties. Near the common BG boundary we interpret score differences descriptively. With inferred scatter the difference is
\begin{equation}
\Delta_{Kq}=\aicc_\kappa-\aicc_q
      =n\ln\!\left(\frac{\mathrm{RSS}_{\kappa}}{\mathrm{RSS}_{q}}\right).
\label{eq:aicdiff}
\end{equation}
Thus \(\Delta_{Kq}<0\) corresponds to a smaller sum of squared log residuals for Kaniadakis. We use \(\lvert\Delta_{Kq}\rvert=2\) as a descriptive threshold within each fitted interval. The data-to-fit ratios show where the fitted curves deviate from the data.

\subsection{High-\texorpdfstring{\(\pt\)}{pT} predictions and interval coverage}\label{app:holdout}

Using the priors and likelihood of appendix~\ref{app:fits}, we fit from the lowest measured momentum through \(p_{\mathrm{cut}}=2,3,\ldots,7\GeVc\). The holdout always contains the same points above \(7\GeVc\). We omit points between the two windows. In figure~\ref{fig:holdout}, the \(pp\) fits use reported diagonal errors. For the four digitized nuclear spectra we infer a common log scatter for each fit from its training points.

At each held-out bin center, \(\widehat y_i\) is the posterior median of the latent yield curve. We give each held-out bin equal weight in the mean absolute log error,
\begin{equation}
\mathcal{E}_{\mathrm{hold}}=
   \frac{1}{n_{\mathrm{hold}}}\sum_{p_{\mathrm T,i}>7\,\mathrm{GeV}/c}
       \left|\ln\!\left(\frac{y_i}{\widehat y_i}\right)\right|.
\label{eq:holdout}
\end{equation}
For the restricted holdout in table~\ref{tab:centralhold}, we include only bins with \(7<\pt\leq11\GeVc\). For each selection we report the lowest tested cutoff at which the Kaniadakis error falls more than \(0.03\) below the Tsallis error.

For the same-energy comparison in figure~\ref{fig:aliceholdout}, we use the ALICE charge-summed differential yields at arithmetic bin centers \cite{alice502light,hepdataALICE502light}. The cutoff grid and full holdout are the same for \(pp\) and Pb+Pb, including all ten Pb+Pb pion centralities. We repeat each fit with both diagonal error models of appendix~\ref{app:errors}, refining the grid near the undeformed boundary where small errors concentrate the posterior.

We average the log-space observation model over the posterior to obtain pointwise predictive intervals. The relative error of each held-out point sets its observation width. Neither the held-out yields nor their errors enter parameter inference. Both treatments leave possible systematic correlations between fitted and held-out bins unmodeled because only marginal errors are available.

\subsection{Local slopes and uncertainty propagation}\label{app:slopes}

In figure~\ref{fig:alicepionshape}, the slope \(-\Delta\ln Y/\Delta\pt\) is calculated between adjacent bin centers and plotted midway. We propagate pointwise statistical errors to the slopes and to the Pb+Pb-to-\(pp\) yield ratio normalized at \(1.95\GeVc\). Adjacent slopes share a bin, and all ratios share the reference bin.

For figure~\ref{fig:inverseslope}, let \(l_i=\ln(Y_i/g_i)\) and \(S_i=-(l_{i+1}-l_i)/(E_{i+1}-E_i)\), with \(g_i=p_{\mathrm T,i}\) and \(E_i=E_{\mathrm T,i}\). We plot \(1/S_i\) at the midpoint in \(E\), propagating the diagonal combined errors through the reciprocal to first order.

Writing \(S=Dl\) and denoting the log-yield covariance by \(C\), we fit \(S\) to finite differences of \(\ln F\) with covariance \(DCD^{\mathsf T}\). Its off-diagonal entries account for shared bins. With all adjacent differences and fixed \(C\), the quadratic residual equals that of the log-yield fit after profiling the normalization. The curves show the continuous \(T_{\rm loc}\) at the fitted parameters.

\subsection{Fits over matched momentum windows}\label{app:windows}

For \(10\)--\(20\%\) Pb+Pb at \(2.76\) and \(5.02\TeV\), we refit the same species at \(\lvert y\rvert<0.5\) over the intersection of momentum windows, using a common inferred-scatter likelihood. We retain each spectrum's published binning. The \(5.02\TeV\) charged-hadron yields are taken from HEPData \cite{hepdataALICE502light}. The \(2.76\TeV\) charged-hadron yields were digitized from figure~4 of ref.~\cite{alice276soft} and averaged over charges. The \(\phi\) yields were digitized from figure~5 of each ALICE publication \cite{alice276phi,alice502phi}.

\clearpage
\bibliographystyle{JHEP}
\bibliography{Manuscript_assets/references}
\end{document}

%% file: Manuscript_assets/aicc_system_window_rows.tex
\(pp\) & All & 73 & 19 & 21 & 33 & \(0.7\) & 71/71 \\
 & \(\leq3\) & 22 & 2 & 8 & 12 & \(3.4\) & 22/22 \\
 & \((3,7]\) & 15 & 8 & 5 & 2 & \(-2.1\) & 14/14 \\
 & \((7,10]\) & 3 & 0 & 2 & 1 & \(0.3\) & 2/2 \\
 & \(>10\) & 33 & 9 & 6 & 18 & \(14.4\) & 33/33 \\
\addlinespace[2pt]
Au+Au & All & 1061 & 166 & 542 & 353 & \(0.0\) & 663/661 \\
 & \(\leq3\) & 783 & 23 & 447 & 313 & \(0.3\) & 440/434 \\
 & \((3,7]\) & 152 & 63 & 70 & 19 & \(-0.6\) & 98/102 \\
 & \((7,10]\) & 58 & 38 & 4 & 16 & \(-10.1\) & 58/58 \\
 & \(>10\) & 68 & 42 & 21 & 5 & \(-9.1\) & 67/67 \\
\addlinespace[2pt]
Pb+Pb & All & 217 & 138 & 46 & 33 & \(-7.6\) & 190/192 \\
 & \(\leq3\) & 20 & 4 & 1 & 15 & \(35.3\) & 19/19 \\
 & \((3,7]\) & 36 & 12 & 21 & 3 & \(-0.2\) & 22/23 \\
 & \((7,10]\) & 32 & 19 & 9 & 4 & \(-4.8\) & 25/26 \\
 & \(>10\) & 129 & 103 & 15 & 11 & \(-15.7\) & 124/124 \\

%% file: Manuscript_assets/aicc_rows.tex
$\pi^\pm$ & 8 & 6 & 0 & 2 & -49.4 & 8 \\
$K^\pm$ & 8 & 8 & 0 & 0 & -61.3 & 8 \\
$p/\bar p$ & 8 & 8 & 0 & 0 & -41.3 & 8 \\
$\phi$ & 8 & 7 & 0 & 1 & -20.1 & 8 \\
$J/\psi$ & 7 & 4 & 1 & 2 & -6.0 & 7 \\
$\Lambda$ & 7 & 7 & 0 & 0 & -19.3 & 7 \\
$\Omega$ & 7 & 3 & 4 & 0 & -1.8 & 4 \\
$\Xi$ & 7 & 7 & 0 & 0 & -11.7 & 7 \\
\midrule
All & 60 & 50 & 5 & 5 & -20.1 & 57 \\

%% file: Manuscript_assets/chi_rows.tex
$D^0$ & 0--10\% & 0.5--43.0 & 22 & 166.53 & 3.86 & 1.72 \\
$D^0$ & 30--50\% & 0.5--43.0 & 22 & 129.37 & 0.84 & 0.30 \\
$D^+$ & 0--10\% & 2.25--43.0 & 19 & 94.48 & 0.64 & 0.57 \\
$D^+$ & 30--50\% & 2.25--43.0 & 19 & 91.59 & 0.26 & 0.31 \\
$D^{*+}$ & 0--10\% & 3.25--43.0 & 17 & 56.50 & 0.38 & 0.45 \\
$D^{*+}$ & 30--50\% & 2.25--30.0 & 18 & 43.28 & 0.27 & 0.28 \\

%% file: Manuscript_assets/official_weight_sensitivity_rows.tex
$\pi^\pm$ & 4/0/6 & 7/0/3 & 4/0/6 & 7/0/3 \\
$K^\pm$ & 9/0/1 & 9/0/1 & 9/0/1 & 9/0/1 \\
$p/\bar p$ & 10/0/0 & 10/0/0 & 10/0/0 & 10/0/0 \\

%% file: Manuscript_assets/alice502_matched_rows.tex
\multicolumn{15}{l}{\emph{Statistical and total systematic}} \\
\(pp\) & \(\pi^\pm\) & 0.76 & 2.88 & 0.55 & 2.09 & 0.25 & 1.44 & 0.14 & 1.19 & 0.07 & 0.94 & 0.05 & 0.76 & 12.39 \\
\(pp\) & \(p/\bar p\) & 1.35 & 4.12 & 0.41 & 2.50 & 0.21 & 1.85 & 0.15 & 1.57 & 0.16 & 1.29 & 0.17 & 1.04 & 13.05 \\
Pb+Pb & \(\pi^\pm\) & 0.53 & 3.32 & 2.06 & 0.36 & 2.75 & 0.86 & 2.60 & 1.10 & 2.18 & 1.11 & 1.81 & 0.98 & 12.37 \\
Pb+Pb & \(p/\bar p\) & 1.71 & 1.32 & 4.85 & 4.77 & 6.77 & 6.75 & 7.03 & 7.02 & 7.10 & 7.09 & 6.98 & 6.95 & 7.02 \\
\addlinespace
\multicolumn{15}{l}{\emph{Statistical only}} \\
\(pp\) & \(\pi^\pm\) & 0.99 & 3.56 & 0.85 & 3.08 & 0.73 & 2.80 & 0.66 & 2.64 & 0.62 & 2.55 & 0.60 & 2.50 & 33.38 \\
\(pp\) & \(p/\bar p\) & 1.56 & 4.53 & 0.86 & 3.30 & 0.67 & 2.90 & 0.63 & 2.81 & 0.58 & 2.73 & 0.41 & 2.35 & 18.88 \\
Pb+Pb & \(\pi^\pm\) & 0.47 & 3.19 & 1.68 & 0.87 & 2.30 & 0.22 & 2.41 & 0.47 & 2.34 & 0.60 & 1.93 & 0.72 & 15.67 \\
Pb+Pb & \(p/\bar p\) & 2.27 & 2.24 & 3.91 & 3.91 & 5.10 & 5.10 & 5.63 & 5.63 & 5.87 & 5.87 & 6.11 & 6.11 & 6.11 \\

%% file: Manuscript_assets/pion_centralities_holdout_rows.tex
0--5\% & 3 & 3 & 3 & 3 & 0/0 & 0/0 \\
5--10\% & 3 & 4 & 3 & 3 & 0/0 & 0/0 \\
10--20\% & 3 & 4 & 3 & 3 & 0/0 & 0/0 \\
20--30\% & 4 & 4 & 3 & 3 & 0/0 & 0/0 \\
30--40\% & 4 & 4 & 3 & 4 & 0/0 & 0/0 \\
40--50\% & 4 & 6 & 4 & 4 & 0/0 & 0/0 \\
50--60\% & 7 & -- & 4 & 4 & 0/0 & 0/2 \\
60--70\% & -- & -- & 5 & 6 & 0/0 & 0/0 \\
70--80\% & -- & -- & -- & -- & 1/0 & 0/0 \\
80--90\% & -- & -- & -- & -- & 9/0 & 3/0 \\

%% file: Manuscript_assets/matched_window_rows.tex
$\pi^\pm$ & 0.11--2.95 & 41/36 & $0.104_{-0.004}^{+0.004}$ & $0.103_{-0.004}^{+0.004}$ & $0.167_{-0.006}^{+0.006}$ & $0.172_{-0.007}^{+0.007}$ \\
$K^\pm$ & 0.23--2.95 & 36/31 & $0.018_{-0.003}^{+0.003}$ & $0.013_{-0.004}^{+0.004}$ & $0.077_{-0.005}^{+0.005}$ & $0.072_{-0.009}^{+0.008}$ \\
$p/\bar p$ & 0.33--4.50 & 42/35 & $0.002_{-0.001}^{+0.003}$ & $0.003_{-0.002}^{+0.005}$ & $0.014_{-0.010}^{+0.015}$ & $0.019_{-0.013}^{+0.021}$ \\
$\phi$ & 0.65--18.02 & 16/23 & $0.117_{-0.010}^{+0.010}$ & $0.125_{-0.008}^{+0.008}$ & $0.152_{-0.006}^{+0.006}$ & $0.158_{-0.005}^{+0.005}$ \\